\documentclass[linenumbers]{aa}
\usepackage{soul}
\usepackage{graphicx}
\usepackage{tabularx}
\usepackage{txfonts}
\usepackage{hyperref}
\usepackage{amsmath}

\begin{document}

\author{
    Alessandro~Bruno\inst{1,2},
    David~Lario\inst{1},
    \and
    Ian~G.~Richardson\inst{1,3}
}

\institute{
Heliophysics Division, NASA Goddard Space Flight Center, Greenbelt, MD, USA\\
\email{alessandro.bruno-1@nasa.gov}
\and
Department of Physics, Catholic University of America, Washington, DC, USA
\and
Department of Astronomy, University of Maryland, College Park, MD, USA
}

\authorrunning{Bruno et al.}
\titlerunning{2025 November 11 Particle Evolution in a Preconditioned Heliosphere}

\title{Energy-Dependent Evolution of the 2025 November 11 Solar Energetic Particle Population in a Preconditioned Heliosphere}

\date{December 15, 2026. Accepted for publication in A\&A}

\abstract{
The 11 November 2025 solar energetic particle (SEP) event produced the major
Ground-Level Enhancement (GLE) 77 following an X5.1 flare and a very fast
coronal mass ejection (CME). Its near-Earth evolution occurred in a heliosphere
strongly structured by preceding broadly Earth-directed eruptions on 9 and
10 November. 
An ENLIL+Cone simulation
driven by the Wang--Sheeley--Arge coronal model indicates that the 10 November
disturbance overtook the interplanetary counterpart of the 9 November eruption
near 1~AU, producing a compressed interaction region. 
A subsequent particle enhancement on 12 November, during
the GLE late phase, occurred while the pre-existing SEP population evolved
within this structure rather than as a conventional shock-coincident energetic
storm particle (ESP) response to an isolated shock. 
We combine proton measurements from the Solar and Galactic Proton Sensor
(SGPS) aboard Geostationary Operational Environmental Satellites 18 and 19 (GOES-18 and GOES-19) 
with near-Earth solar-wind and magnetic-field observations and worldwide neutron-monitor (NM) measurements. 
Following two
closely spaced shock arrivals, the several-MeV proton intensities exhibited a
pronounced structured enhancement with two local maxima, whereas the response
became progressively weaker toward higher energies. Across the SGPS
differential channels, the intensity ratio relative to the immediate
pre-shock state was strongly energy dependent, reaching values of order 100 at
a few MeV and decreasing rapidly toward hundreds of MeV. 
Remarkably, the enhancement
remained detectable in the SGPS $>$500~MeV integral channel and in multiple
NMs, although at much smaller amplitudes, showing that the disturbance affected
the pre-existing population up to relativistic energies. Because this
high-energy feature was superposed on the decaying GLE population and developed
during the post-shock evolution, it is naturally interpreted as modification
and redistribution of pre-existing relativistic particles rather than as a
locally (re)accelerated component. At lower energies, additional shock-related
energization remains possible. These observations show that heliospheric
preconditioning can actively reshape an existing SEP/GLE population over a
broad energy range.
}

\keywords{acceleration of particles -- Sun: coronal mass ejections (CMEs) -- Sun: heliosphere -- Sun: particle emission -- Sun: solar wind -- interplanetary medium}

\maketitle

\section{Introduction}

Solar energetic particle (SEP) intensities measured near 1~AU are shaped by
acceleration near the Sun, interplanetary transport, and subsequent
interactions with magnetic and plasma structures in the solar wind. Energetic
storm particle (ESP) events provide a clear example of the latter influence:
particle intensities can increase in association with interplanetary shocks,
but the magnitude, timing, and energy dependence of the response depend on the
shock properties, the pre-existing particle population, and the surrounding
heliospheric environment \citep[e.g.,][]{Ameri2023,Lario2023}. A
shock-associated enhancement therefore does not by itself establish whether
the observed particles were freshly accelerated locally, compressed or
reaccelerated from an existing population, temporarily confined, or
redistributed by transport within the surrounding 
structure.

The interpretation becomes more complex when preceding eruptions have already
modified the heliosphere. Coronal mass ejections (CMEs) and their
interplanetary counterparts (ICMEs) can restructure the large-scale magnetic
field, alter magnetic connectivity, modify particle transport, and change the
energetic seed population available to subsequent shocks. The net effect
depends critically on the relative locations of the source, transient
structures, and observer. In a statistical study of 147 western SEP proton
events observed at 9--15 and 15--40~MeV energies, \citet{LarioKarelitz2014}
found that events occurring within a preceding ICME, or after the ICME had
propagated beyond the observer, had on average larger peak intensities than
events observed in the absence of ICMEs. In contrast, events for which an
Earth-directed ICME remained between the Sun and the observer tended to have
lower proton peak intensities. Event studies likewise show that intervening
magnetic-field enhancements can delay or attenuate SEP propagation, whereas
substantially larger intensities may be observed after such structures have
moved beyond the observer \citep{Lario2008}. Large-scale transient magnetic
topology can also provide particle access along paths substantially different
from a nominal Parker spiral \citep{Richardson1991,RichardsonCane1996}. However,
the presence of a preceding CME does not by itself determine whether its effect
on a later SEP event will be enhancing or inhibiting.

Preceding eruptions can also modify the particle population on which a later
shock acts. Remnant particles from earlier flare- and CME-driven acceleration
episodes may still be present and can subsequently be further accelerated by a
later shock \citep{Wijsen2023}. Statistical studies have reported an
association between large SEP events and preceding wide CMEs from the same
source region \citep{Gopalswamy2004}, motivating the ``twin-CME'' scenario in
which a preceding eruption may enhance the seed population and turbulence
encountered by a subsequent CME-driven shock \citep{Li2012}. However, the
physical role of the preceding CME remains debated. \citet{Kahler_2014} found
no clear dependence of SEP intensity on the timing, number, width, or speed of
preceding CMEs and suggested that the association may instead partly reflect
enhanced pre-event energetic-particle populations during periods of increased
solar activity.

Disturbed interplanetary conditions are also common during Ground-Level
Enhancements (GLEs). In a study of ten GLEs in solar cycle 23, \citet{Masson2012} found
that seven occurred in the vicinity of ICMEs or other transient structures,
while \citet{Rouillard2016} found that only two of the 16 GLEs occurring between 1997 and 
2012 were observed in undisturbed solar wind. The 17 May 2012 GLE provides a particularly
clear example: the release of GeV particles coincided with the development of
a supercritical coronal shock, whereas magnetic connection to the near-Earth
environment was established through a magnetic cloud produced by an earlier
eruption from the same active region \citep{Rouillard2016}. \citet{Palmerio2021}
subsequently showed that this preceding structure provided direct connectivity
for efficient SEP transport over a broad range of heliolongitudes. Such
observations do not imply that disturbed solar-wind conditions are required for
relativistic-particle acceleration, but they demonstrate that preceding
eruptions can modify the magnetic environment and connectivity for later SEP propagation.

Transient structures can modify the directional distribution of
relativistic particles through pitch-angle scattering, reflection, and
changing magnetic connectivity. \citet{BrunoDalla2026} showed that the early
anisotropy of well-observed GLEs depends strongly on the magnetic connection
angle---the angular separation between the solar source and the nominal
Parker-spiral magnetic footpoint of Earth---highlighting the coupled roles of
connectivity and interplanetary transport. Since neutron monitors (NMs) sample
different asymptotic viewing directions, changes in particle anisotropy can
produce pronounced station-to-station differences in addition to rigidity-dependent effects.

Although these effects occur across a broad energy range, the
relativistic-particle response is of particular interest here because ordinary
ESP enhancements at 1~AU are dominated by lower-energy ($\lesssim$20 MeV) particles, whereas
substantial shock-associated extensions toward $\sim100$~MeV and above are
comparatively uncommon. In a 43-year survey of proton enhancements above
40~MeV, \citet{Lario2023} found that the largest high-energy ESP intensity
increases tended to occur when additional interplanetary structures were
present, including intervening ICMEs and unrelated shocks. The 20 October 1989
event provides an extreme example: its proton enhancement extended beyond
685~MeV, yet the high-energy population was attributed to confinement within a
complex plasma structure rather than to local shock acceleration
\citep{LarioDecker2002}.

Large-scale solar-wind structures can also be identified through their
modulation of galactic cosmic rays. In particular, Forbush decreases are
commonly associated with the passage of interplanetary shocks, compressed
sheath regions, and ICMEs, which reduce the observed galactic-cosmic-ray
intensity \citep{Cane2000,RichardsonCane2011}. 
Following a GLE, NM observations can therefore contain both a
decaying solar-particle contribution and the developing galactic-cosmic-ray
suppression associated with the approaching/passing interplanetary
structures.

The 11 November 2025 event, which produced GLE~77, provides an unusually useful setting in which to examine these effects. The SEP population propagated through a heliosphere strongly structured by CMEs launched on 9 and 10 November with significant Earthward components. During the late phase of the GLE, two closely spaced shock arrivals were accompanied by a pronounced response at few-to-tens of MeV energies and a much weaker perturbation of the relativistic population. The interval surrounding these shocks is the principal focus of the present study. We combine proton measurements from the Solar and Galactic Proton Sensor (SGPS) aboard the Geostationary Operational Environmental Satellites 18 and 19 (GOES-18 and GOES-19) with worldwide NM observations, near-Earth solar-wind and interplanetary magnetic-field (IMF) measurements, the symmetric H-component (SYM-H) geomagnetic index, and context provided by the ADAPT-driven Wang--Sheeley--Arge (WSA)--ENLIL+Cone model \citep{Mays2015}. Our objective is to determine how the pre-existing particle population, whose composition varied with energy, was modified as these interacting structures reached the near-Earth environment. 
Here, we use ``heliospheric preconditioning'' to refer primarily to the disturbed interplanetary environment produced by the preceding eruptions, including the interacting plasma structures and pre-existing energetic-particle population encountered by the 11 November particles. This does not necessarily imply enhanced particle-acceleration efficiency at the later near-Earth shocks.

\section{Event Context}

\subsection{GLE 77 and the parent eruption}
The onset of the 11 November 2025 GLE occurred shortly after 10~UT. 
It did not begin from a quiet energetic-particle background: an SEP event associated with
the 10 November 09:36~UT CME was still in progress, with an appreciable residual
contribution at energies $\lesssim$40 MeV in the GOES observations. 
The 11 November event added a much harder
component extending to relativistic energies. Consequently, the particle
population present near Earth after the GLE onset was intrinsically
energy-dependent and contained contributions from more than one SEP event. 
The onset also occurred within an ICME interval identified in the Richardson--Cane near-Earth ICME catalog, extending from 18:00~UT on 10 November to 00:00~UT on 12 November. The immediate near-Earth environment at the onset of GLE~77 was therefore already disturbed.

In
terms of the time-integrated relative NM count-rate enhancement, GLE~77 was the
strongest since September 1989 (GLE~42) and the fourth strongest of the
neutron-monitor era \citep{Mishev2026}. \citet{Mishev2026} identified a short
impulsive phase, lasting approximately 10:10--10:50~UT, with a hard spectrum and
a highly anisotropic particle distribution. This component was detected by
only about half of the NM network, including stations with cutoff rigidities as
high as approximately 12~GV. The subsequent gradual phase was detected by most
high- and mid-latitude stations with $R_c<5$~GV and had a softer spectrum and a
much less anisotropic particle distribution. 

\begin{table*}[!t]
\centering
\begin{tabular}{c|ccc|cccc}
& \multicolumn{3}{c|}{Flare}
& \multicolumn{4}{c}{CME} \\
\hline
Date &
start/peak/end &
class &
location &
1$^{st}$app. &
direction &
speed &
half-angle \\
& [UT] & & & [UT] & & [km s$^{-1}$] & [$^\circ$] \\
\hline
Nov 9  & 07:01 / 07:35 / 07:55 & X1.7 & N27E03 & 07:24 & N18W02 & 734  & 45 \\
Nov 10 & 08:55 / 09:19 / 10:19 & X1.2 & N25W16 & 09:36 & N08W19 & 1298 & 33 \\
Nov 10 & --- & FE & N25W18 & 13:08 & N23W00 & 630 & 27 \\
Nov 11 & 09:49 / 10:04 / 10:17 & X5.1 & N27W27 & 10:23 & N24W22 & 1856 & 45 \\
\hline
\end{tabular}
\caption{Solar-source and CME parameters for the four cone inputs used in the
2-AU ADAPT-driven WSA--ENLIL+Cone simulation. CME parameters are the DONKI
multi-viewpoint values adopted as model inputs; the near-Earth shock
associations are discussed separately in the text.}
\label{tab:cme_sequence}
\end{table*}

The parent eruption was an X5.1 flare from NOAA active region (AR)~14274 at
N27W27, beginning at 09:49~UT and peaking at 10:04~UT. The NASA Community Coordinated Modeling Center
(CCMC) Database Of Notifications, Knowledge, Information
(DONKI) catalog identifies the associated CME in coronagraph observations at 10:23~UT and gives
a reconstructed speed of 1856~km\,s$^{-1}$, direction N24W22, and a
$45^\circ$ half-angle. The Coordinated Data Analysis Workshop (CDAW) Halo CME catalog classifies the event as a full
halo and gives a deprojected ``space speed'' of 2064~km\,s$^{-1}$,
as observed by the
Large Angle and Spectrometric Coronagraph (LASCO)
on board the Solar and Heliospheric Observatory (SOHO). A quadratic height--time fit implies an apparent plane-of-the-sky speed of $\sim$2200~km\,s$^{-1}$ at the first C2 coronagraph measurement at 5.23 solar radii, followed by substantial
deceleration through the C3 field of view. 

The very large speed already attained when the CME entered the C2 coronagraph
field of view is consistent with the high-energy character of the event prompt phase.
GLE-associated CMEs tend to be unusually fast in the low corona, and
relativistic-particle release commonly occurs while the CME-driven shock is
still within only a few solar radii of the Sun \citep[e.g.,][]{Gopalswamy2012}.
The CME kinematics alone, however, do not identify the detailed acceleration
mechanism.

The western flare location should not be taken to imply particularly favorable
magnetic connectivity to Earth. The nominal Parker-spiral footpoint estimated 
from the measured solar-wind speed was near N03W54. Relative to this footpoint, the flare site was
located approximately $27^\circ$ eastward in longitude and $24^\circ$ northward
in latitude, corresponding to a spherical angular separation of about
$35^\circ$. The CME propagation direction was separated from the same footpoint
by about $37^\circ$. 
However, the actual magnetic connectivity was significantly modified by the
strongly disturbed heliospheric conditions produced by the preceding eruptions.
 
\subsection{Preceding solar activity and CME sequence}

The complex near-Earth environment encountered during the event motivates examination 
of the preceding solar
activity. Table~\ref{tab:cme_sequence} summarizes the four eruptions used as
cone inputs to the ADAPT-driven WSA--ENLIL+Cone simulation, based on
the DONKI catalog.
The CME first-appearance times, speeds, propagation directions, and angular half-widths
are the real-time multi-viewpoint estimates adopted by the Moon to Mars Space
Weather Analysis Office (M2M SWAO) and CCMC. The reconstructions use
coronagraph observations from SOHO/LASCO, STEREO-A/COR2, and the GOES Compact
Coronagraph 1. For comparison we also refer to the CDAW SOHO/LASCO CME and Halo
CME catalogs.

The first two preceding disturbances 
were associated with X-class flares from
the same AR 14274.
The 9 November CME followed an X1.7 flare from N27E03
and was first identified in the coronagraph observations at 07:24~UT, with a
DONKI reconstructed speed of 734~km\,s$^{-1}$, direction N18W02, and
$45^\circ$ half-angle. The CDAW Halo CME catalog gives a deprojected space speed
of 1136~km\,s$^{-1}$. The 10 November 09:36~UT CME followed an X1.2 flare from
N25W16; DONKI gives 1298~km\,s$^{-1}$, N08W19, and a $33^\circ$ half-angle,
while the CDAW Halo CME catalog gives a deprojected space speed of
1140~km\,s$^{-1}$. 
High-resolution optical imaging with the GREGOR solar telescope showed strong shear, sunspot rotation, and a highly stressed magnetic configuration in the source AR shortly before the X1.2 flare \citep{Denker2025}.

A third, fainter CME was identified in the DONKI catalog at 13:08~UT on
10 November and associated with a filament eruption near N25W18 rather than
with a cataloged GOES flare. Its reconstructed speed, direction, and half-angle
are 630~km\,s$^{-1}$, N23W00, and $27^\circ$, respectively. 
This disturbance has
no separate entry in the CDAW/LASCO CME catalog.
Its contribution to
the later near-Earth structure cannot be isolated independently in the in-situ
observations and is therefore considered primarily through the heliospheric
modeling below.

The three eruptions launched on 9 and 10 November all had significant Earthward
components and were well positioned to alter the Sun--Earth propagation
corridor 
before the SEP population and CME associated with GLE 77 on November 11 traversed it.
The 10 November 09:36 UT eruption also produced an SEP event that was still
in progress when GLE 77 began. Thus the preconditioning was not limited to
the plasma and magnetic environment but also included a pre-existing
energetic-particle population, particularly at lower energies.

\begin{figure*}[!t]
  \centering
  \includegraphics[width=0.80\linewidth]{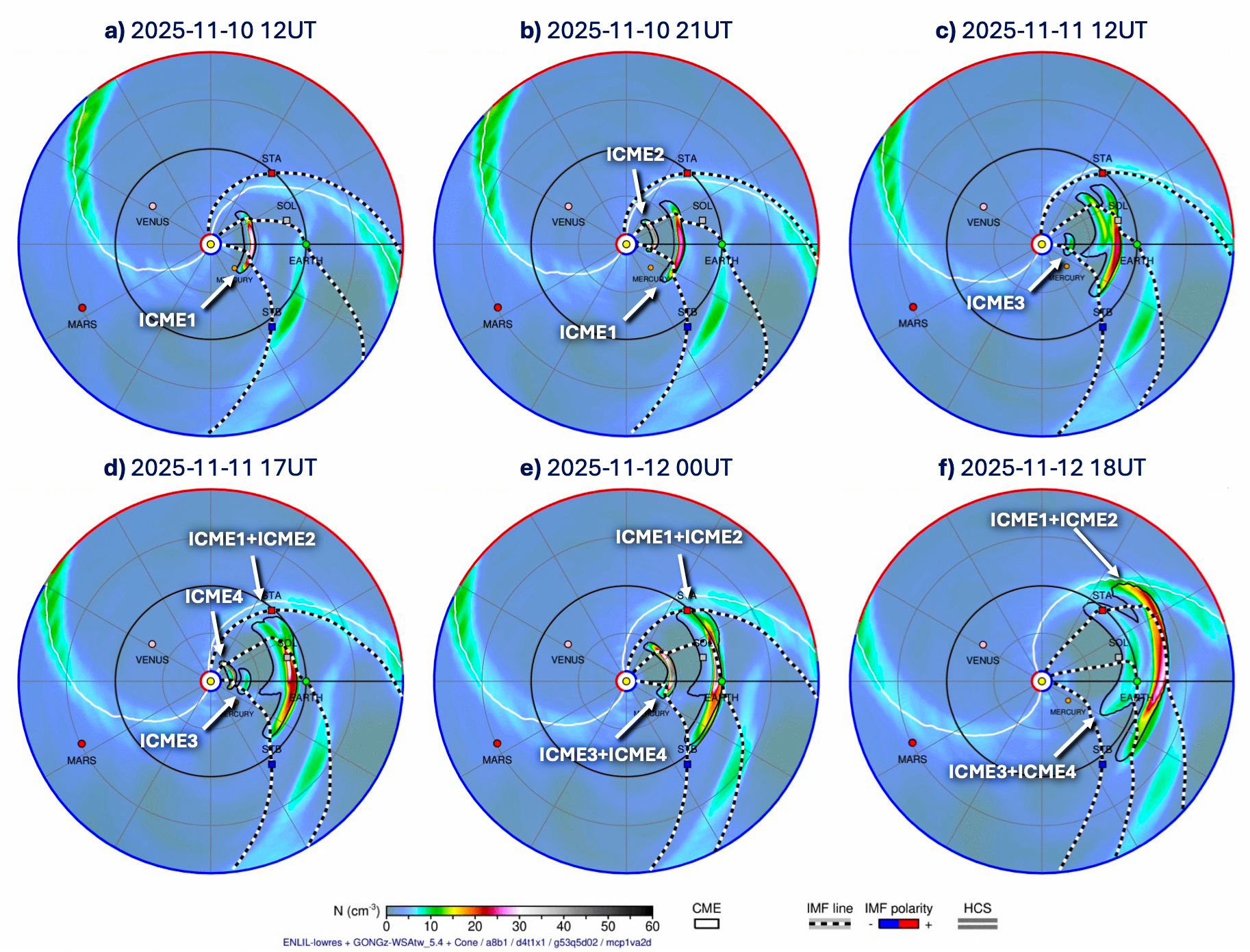}
  \caption{
  2-AU ADAPT-driven WSA--ENLIL+Cone simulation of the four-CME sequence based
  on the CME inputs listed in Table~\ref{tab:cme_sequence}: 9 November 07:24 UT
  (ICME1), 10 November 09:36 UT (ICME2), 10 November 13:08 UT (ICME3), and
  11 November 10:23 UT (ICME4). 
  Shown is the modeled ecliptic-plane distribution of the radially scaled
solar-wind proton density at six times. Dashed curves show modeled IMF
lines traced sunward from Earth, STEREO-A, and STEREO-B (no longer operational).
  The locations of the relevant spacecraft and planets, including Solar Orbiter,
are also shown.
  }
  \label{fig:context}
\end{figure*}

\subsection{Large-scale heliospheric context}
\label{sec:preconditioned}

Figure~\ref{fig:context} shows the corresponding ADAPT-driven
WSA--ENLIL+Cone evolution with a 2 AU outer boundary (CCMC/DONKI run 42645). 
The simulation is
used to illustrate the large-scale propagation and interaction of the
successive disturbances.
Panels (a) and (b) show the early propagation of the disturbances associated
with the 9 November 07:24~UT and 10 November 09:36~UT CMEs, marked ICME1 and
ICME2. 
In the reconstruction, the faster ICME2 progressively closes on the
preceding ICME1 structure, and by 17~UT on 11 November [panel (d)] the
two disturbances are already interacting near 1~AU. By 00~UT on
12 November [panel (e)], the resulting compound structure has progressed
into the near-Earth region.




A second ICME--ICME interaction develops farther upstream. Panel (c) shows the
interplanetary counterpart of the fainter 10 November 13:08~UT filament-eruption
CME (ICME3). By 17~UT on 11 November [panel (d)], the much faster ICME associated with the GLE (ICME4) has rapidly closed on this preceding disturbance. At 00~UT
on 12 November [panel (e)], the two modeled disturbances form a compound
structure that remains upstream of Earth while the first interaction is
occurring near Earth. 

The ICME3--ICME4 compound disturbance subsequently approaches Earth by
18~UT on 12 November [panel (f)].
The
DONKI catalog also identifies an earlier 7 November CME from AR~14274 with a
possible glancing impact at Earth on 9 November. It may have contributed to the
already perturbed heliosphere, but its specific role cannot be isolated and it
is not included among the four cone inputs considered here.

\subsection{Near-Earth evolution}
\label{sec:nearearth}

\begin{figure}[!htbp]
  \centering
  \includegraphics[width=0.98\linewidth]{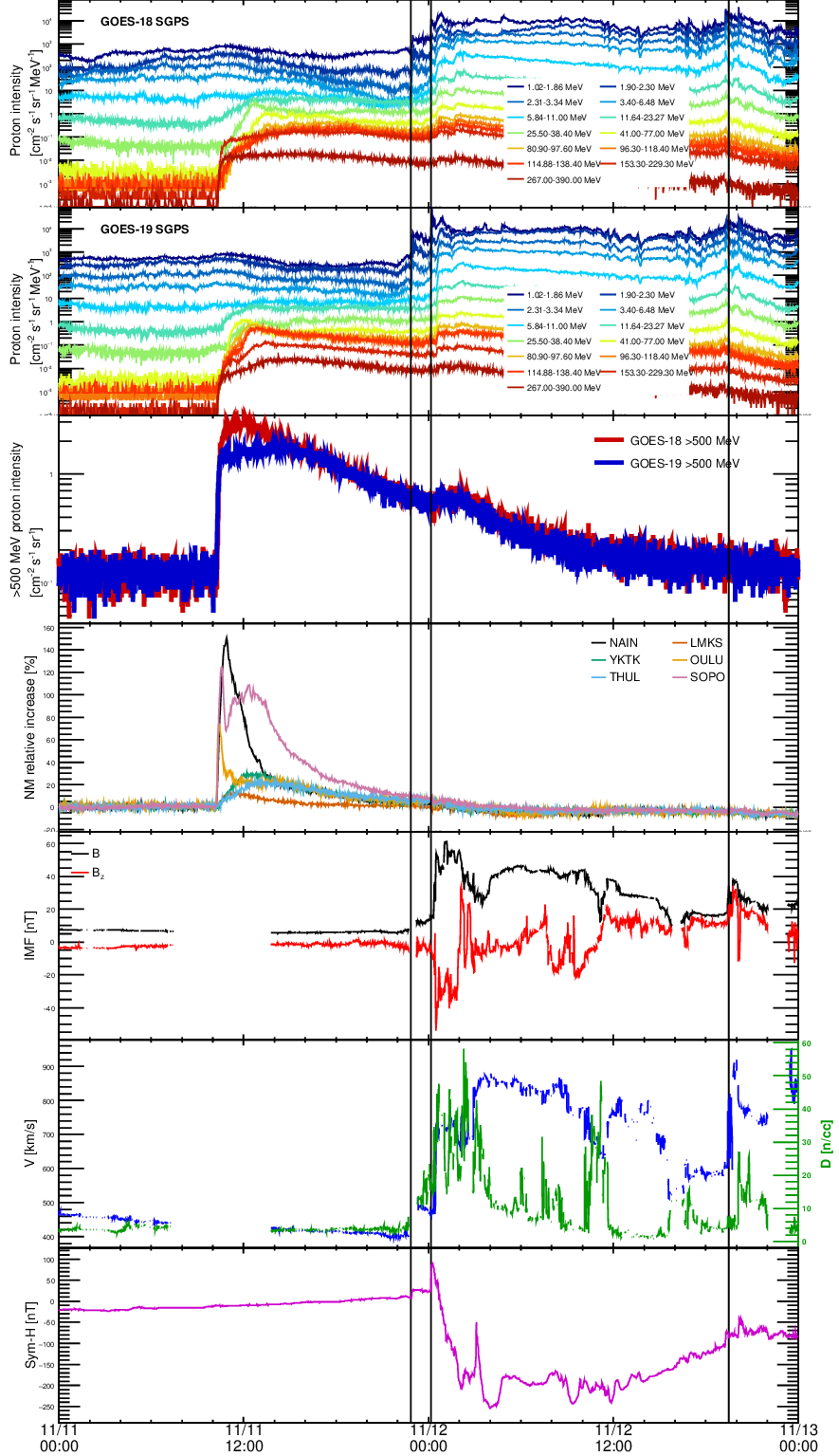}
  \caption{
  Overview of the 11--13 November 2025 event. From top to bottom: GOES-18 and
  GOES-19 SGPS differential proton intensities; GOES-18 and GOES-19 SGPS
  integral proton intensities above 500~MeV; representative NM relative
  count-rate changes; IMF magnitude and GSM $B_z$; solar-wind speed and proton
  density; and SYM-H. GOES, OMNI, and SYM-H are shown at 1-min cadence, and NMs
  at 2-min cadence. Solid vertical lines mark S1, S2, and S4.}
  \label{fig:overview}
\end{figure}

Figure~\ref{fig:overview} provides the broad observational context from 11--13 November. From top to bottom, it shows the GOES-18 and GOES-19 SGPS differential proton intensities, the corresponding $>500$~MeV integral proton intensities, representative NM responses, the near-Earth IMF magnitude and the north-south component $B_z$, solar-wind speed and proton density, and the SYM-H geomagnetic index. The detailed data products and analysis procedures are described in Section~\ref{Data and Analysis Methods}.

The preliminary 2025 sudden-commencement (SC) list from the International
Service on Rapid Magnetic Variations (SRMV) at Ebre Observatory identifies
S1 at 22:52~UT on 11 November and S2 at 00:09~UT on 12 November,
separated by 77~min. The large-scale chronology in
Figure~\ref{fig:context} is consistent with associating S1 with the
9 November disturbance and S2 with the 10 November 09:36~UT disturbance,
while the later shock at approximately 19:30~UT on 12 November (S4, following the shock numbering adopted here) is
associated with the 11 November parent CME (ICME4). These associations are
not treated as uniquely determined ejecta trackings. The interval between
S1 and S2 is predominantly sheath-like and does not contain a clearly
separable 9 November ICME ejecta interval, consistent with the compressed
interacting configuration suggested by the model.

The three solid vertical lines in Figure~\ref{fig:overview} mark S1, S2,
and S4. No additional particle-peak times are used as global event markers
because the detailed post-shock maxima depend on both energy and spacecraft.

The SEP observations show that the 11 November event began on top of an already
elevated low-energy population associated with the 10 November event. 
The two SEP events differ strongly in their energy-dependence: 
the
residual 10 November contribution is most prominent at lower energies, whereas
the higher-energy population after the GLE onset is dominated by the 11 November
event. 
The responses of the two GOES spacecraft, separated by only about 4 hours in
magnetic local time (MLT), differ markedly during the initial phase,
indicating a strongly anisotropic particle distribution. Specifically,
GOES-18 measured systematically higher proton intensities than GOES-19 across
essentially the full SGPS energy range, including the $>500$~MeV integral
channel. The origin of the spacecraft-to-spacecraft differences is expected
to depend on energy. At hundreds of MeV, where geomagnetic shielding is
comparatively weak, differences between the GOES-18 and GOES-19 measurements
are expected to be dominated by the anisotropic interplanetary particle
distribution and the different viewing geometries of the two spacecraft. At
lower energies, differences in geomagnetic cutoff and transmission associated
with the spacecraft locations and look directions can also be substantial.
Instrument-response and calibration differences may provide an additional
contribution. This interpretation is consistent with the highly heterogeneous
response across the NM network, with NAIN recording the largest increase.

Late on 11 November, as the S1--S2 complex reaches Earth, the particle
response becomes strongly energy dependent. At few-to-tens of MeV, both
GOES spacecraft show a structured enhancement. An initial increase occurs
around S1 and strengthens around and after S2; at several MeV the post-S2
response contains two local maxima, most clearly resolved in GOES-18,
while GOES-19 shows the same broad enhancement with different detailed
timing and amplitude. At relativistic energies the response is much weaker. The
GOES-18 and GOES-19 $>500$~MeV channels show a modest upward departure
from the ongoing GLE decay around and after S2, after which the decay
continues, without a comparably pronounced two-peak structure. Several NMs
also show contemporaneous but station-dependent changes before the network
evolves into the negative relative count rates of the developing Forbush
decrease. The broadly similar high-energy changes observed by both GOES
spacecraft and the NM network, together with the weaker sensitivity of such
particles to geomagnetic transmission, support a heliospheric contribution
to the post-S1--S2 high-energy response, although the amplitudes
remain observer dependent.

\begin{figure}[!htbp]
  \centering
  \includegraphics[width=0.98\linewidth]{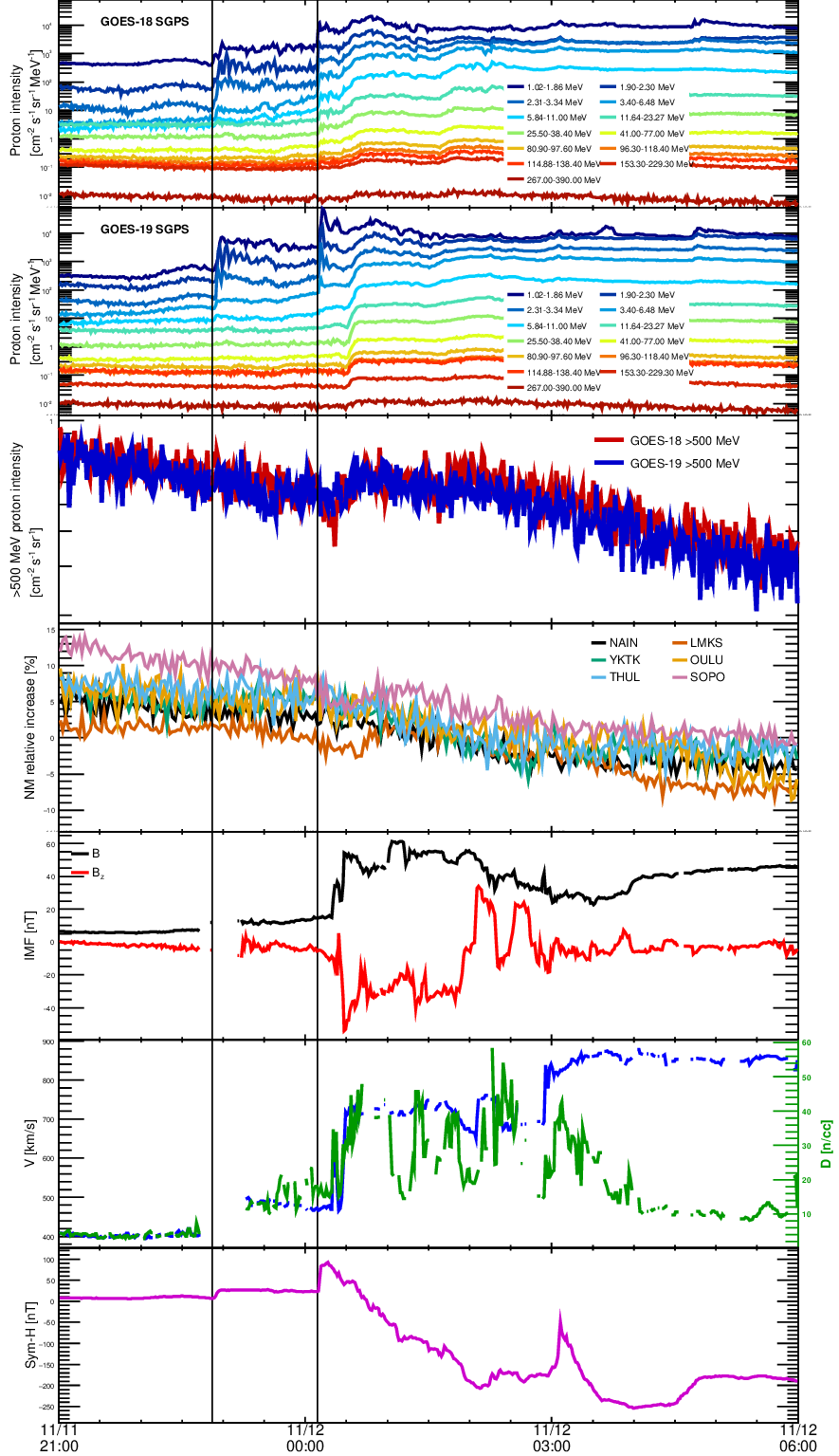}
  \caption{
  Focused view from 21~UT on 11 November to 06~UT on 12 November, with the same
  panel ordering, cadence, and line definitions as Figure~\ref{fig:overview}.
  The figure emphasizes the spacecraft-dependent low-energy proton morphology,
  the weaker broad response in the two $>500$~MeV channels, the NM
  station-to-station differences, and the structured IMF and solar-wind
  environment surrounding S1 and S2.}
  \label{fig:zoom}
\end{figure}

Figure~\ref{fig:zoom} expands the principal interval from 21~UT on
11 November to 06~UT on 12 November. The expanded view shows an initial
low-energy proton increase around S1, followed after S2 by a stronger and
more structured response. At several MeV, two local maxima are most clearly
resolved by GOES-18, the first at approximately 00:40~UT and the second
around 01:45--02:00~UT on 12 November. In contrast, the $>500$~MeV
channels show only a modest broad enhancement superposed on the continuing
GLE decay, while the NM responses remain strongly station dependent.
The
IMF and solar-wind measurements show large and rapid variations throughout
the S1--S2 interval, including enhanced magnetic-field magnitude, solar-wind
speed, and proton density and strong variations in $B_z$. The apparent
timing offsets between some propagated OMNI discontinuities and the
ground-based SC, particle, and geomagnetic signatures are discussed in
Section~\ref{sec:omni}; the OMNI measurements are used here to characterize
the broader plasma and magnetic environment rather than to establish
precise relative timing.
SYM-H underwent a sharp negative excursion, reaching a minimum of
$-207$~nT at 02:07~UT on 12 November, and the NOAA Space Weather
Prediction Center (SWPC) reported G4 (Severe) storm levels at 01:20~UT.

\section{Data and Analysis Methods}
\label{Data and Analysis Methods}

\subsection{Timing markers and physical intervals}


S1 and S2 are placed at 22:52~UT on 11 November and 00:09~UT on 12 November,
respectively, using the ground-based SC times from the Ebre Observatory 2025 list rather
than the propagated OMNI step times. These shock times provide the objective
timing reference for the quantitative proton analysis.

Because the timing and prominence of the post-S2 maxima described above vary
with energy and between GOES-18 and GOES-19, the spectral intervals are not
defined from particle-intensity peaks. Instead, we use five common intervals,
A--E (Table~\ref{tab:intervals}), that are independent of the measured proton
morphology.
Interval A is the one-hour pre-S1 reference state,
B spans S1--S2, and C--E are three consecutive one-hour intervals after S2.
This construction applies the same physical time windows to both spacecraft and
all differential energy channels. Interval A is already elevated and evolving
rather than a quiet background; the implications of this reference choice for
the spectral ratios are discussed in Section~\ref{GOES}.

\begin{table}[t]
\centering
\caption{Shock-relative intervals for the GOES spectral analysis.}
\label{tab:intervals}
\begin{tabular}{llll}
\hline
Int. & Start (UT) & End (UT) & Physical definition \\
\hline
A & Nov 11 21:52 & Nov 11 22:52 & pre-S1 reference \\
B & Nov 11 22:52 & Nov 12 00:09 & S1--S2 \\
C & Nov 12 00:09 & Nov 12 01:09 & 0--1 hr post-S2 \\
D & Nov 12 01:09 & Nov 12 02:09 & 1--2 hr post-S2 \\
E & Nov 12 02:09 & Nov 12 03:09 & 2--3 hr post-S2 \\
\hline
\end{tabular}
\end{table}

\subsection{GOES-18 and GOES-19 SGPS proton measurements}
\label{GOES}

We use 
1-min proton measurements from the westward-looking SGPS
unit on both GOES-18 and GOES-19. The westward-looking unit is preferred
because it is generally less affected than the eastward-looking unit by
geomagnetic shielding associated with the proton east--west effect
\citep{Rodriguez2010,Kress2021}. The measurements nevertheless remain subject
to energy-, spacecraft-location-, and look-direction-dependent geomagnetic
cutoff effects, particularly at lower energies. GOES-18 and GOES-19 are
therefore used together to distinguish broad features common to both
measurements from details that depend on spacecraft location, viewing geometry,
geomagnetic transmission, or flight-unit response. They are not treated as
independent heliospheric observers, but rather as two geostationary
measurements with different observing conditions.

Each SGPS provides 13 differential proton channels from approximately 1 to
390~MeV and a native integral channel above 500~MeV. For the Level-2 products
used here, the flight-model FWHM response bounds adopted for the two spacecraft
are the same:
1.02--1.86, 1.90--2.30, 2.31--3.34, 3.40--6.48, 5.84--11.00,
11.64--23.27, 25.50--38.40, 41.00--77.00, 80.90--97.60,
96.30--118.40, 114.88--138.40, 153.30--229.30, and 267--390~MeV.
Neighboring response ranges overlap in several cases; the channels are analyzed
as reported in the Level-2 product rather than combined into mutually exclusive
bins. Although the adopted FWHM bounds are common, the GOES-18 and GOES-19
measurements are analyzed independently because their measured spectra and time
profiles differ.

For spacecraft $s$ and channel $k$, the differential intensity is denoted
$j_{s,k}(t)$. Because the effective energy of a finite-width channel depends on
the SEP-event spectral shape, the interval-mean spectra are not plotted simply
at fixed geometric-mean energies. Instead, we follow the iterative
piecewise-power-law procedure of \citet{Kress2021}. 

\begin{figure}[!tbp]
  \centering
  \includegraphics[width=0.98\linewidth]{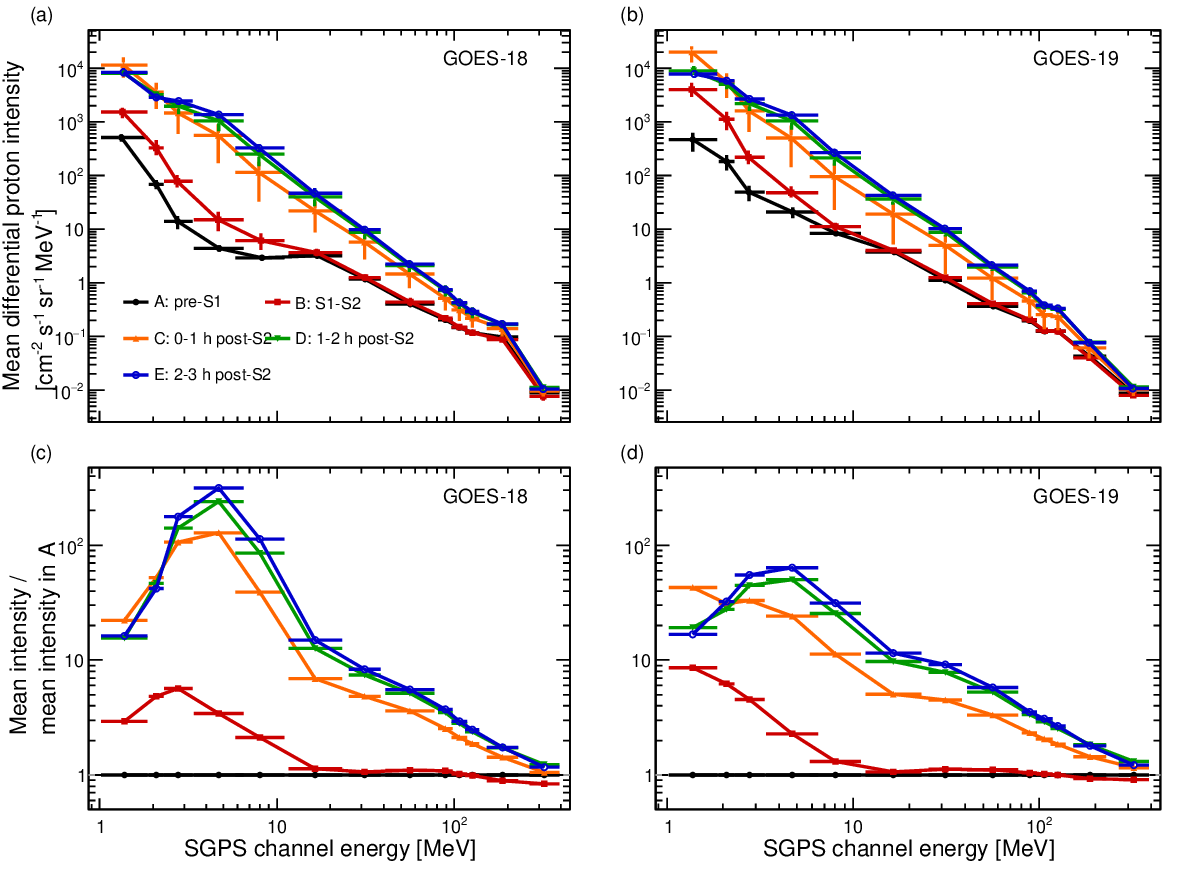}
  \caption{
  Energy-dependent evolution of the GOES SGPS differential proton measurements during the shock-relative intervals A--E defined in Table~\ref{tab:intervals}. Panels (a) and (b) show the interval-mean spectra for GOES-18 and -19, respectively; horizontal bars indicate the flight-model FWHM channel-response bounds and vertical ranges the 16th--84th percentiles of the 1-min measurements. 
  Panels (c) and (d) show the corresponding ratios to the pre-S1 reference interval A. 
  }
  \label{fig:energyspectra}
\end{figure}

Figure~\ref{fig:energyspectra} summarizes the energy-dependent evolution of the GOES-18 and GOES-19 differential proton measurements during intervals A--E. Panels (a) and (b) show the interval-mean spectra for GOES-18 and GOES-19, respectively, while panels (c) and (d) show the corresponding intensity ratios relative to the pre-S1 interval A.
For each spacecraft and interval $i$, we calculate the arithmetic mean
differential intensity. The vertical bars in the absolute-spectrum panels
span the 16th--84th percentiles of the positive 1-min measurements within that
interval. 
To characterize the
spectral modification relative to the immediate pre-S1 state, we define
${\cal R}_{i,s,k} = \left<j_{s,k}\right>_i / 
     \left<j_{s,k}\right>_A$.
Interval A samples the locally observed, already-elevated pre-S1 SEP
population and is not intended to represent a quiet background or an
extrapolated undisturbed decay. In particular, the lower-energy reference
spectrum can contain a residual contribution from the prior 10 November SEP event in
addition to the 11 November population. Consequently, the energy dependence of
${\cal R}_{i,s,k}$ reflects modification of this mixed pre-existing population,
not amplification of a single-event spectrum.

Because the spectrum-dependent effective energy of a channel can differ
between interval $i$ and interval A, the intensity ratios shown in the figure use the fixed
geometric-mean coordinate. 
Horizontal bars again span the FWHM bounds. No vertical bars are shown for the
ratios because the within-interval percentile ranges do not translate into a
simple uncertainty estimate for ratios of interval means. The ratios are
therefore used only as descriptive measures of the energy-dependent
modification. The two spacecraft are kept separate throughout this analysis;
we do not average their spectra or ratios.

The SGPS $>$500~MeV channels, denoted
$J_{>500}^{18}(t)$ and $J_{>500}^{19}(t)$, are retained at their native 1-min
cadence. They are used as high-energy time-profile diagnostics and are not
interpreted as additional differential spectral points or directly compared in
amplitude with the 267--390~MeV differential channel.

\subsection{IMF, solar-wind, and geomagnetic measurements}
\label{sec:omni}

We use 1-min OMNI high-resolution IMF and solar-wind data. Measurements from
upstream spacecraft are propagated to the modeled nose of Earth's bow shock,
and the OMNI time tags represent the estimated target-arrival times rather than
the original spacecraft observation times. The propagation uses phase-front
information and can produce timing offsets, temporal smearing, or ``ringing''
when the solar wind is highly structured.\footnote{See the NASA/SPDF OMNI
documentation at \url{https://omniweb.gsfc.nasa.gov/html/sc_merge_data1.html}.}

This limitation is directly relevant to the present event: around S1 and S2,
the largest discontinuities in the propagated IMF and plasma series can appear
several minutes later than the ground-based SC times. We therefore adopt the
Ebre/IAGA--ISGI SC times as the near-Earth shock timing references and use OMNI
only to characterize the surrounding IMF and plasma state. We do not perform a
point-by-point or interval-normalized quantitative correlation between the
proton measurements and the propagated OMNI plasma variables.

The quantities shown in Figures~\ref{fig:overview} and \ref{fig:zoom} are the
magnetic-field magnitude $B$, GSM $B_z$, solar-wind speed $V_{\rm sw}$, and
proton density $n_p$. The 1-min SYM-H index provides the corresponding
geomagnetic context. The S1 and S2 timing markers themselves are taken from the
ground-based SC list described above.

For additional heliospheric context, we also examined proton measurements
from Wind/3DP near L1 and Solar Orbiter/EPD. These measurements are used
qualitatively in Section~\ref{Discussion} and are not included in the quantitative shock-relative spectral analysis.
  
\subsection{NM analysis}

We use pressure- and efficiency-corrected 2-min count rates from 28 NM stations
spanning nominal vertical cutoff rigidities of approximately 0.01--11.5~GV and
altitudes from sea level to more than 3500~m. The NMDB product is formed from
the original 1-min measurements and reports timestamps at the beginning of each
2-min average. For each station, the reference count rate $C_{\rm ref}$ is the
mean over 10 November 00~UT to 11 November 00~UT, and the relative count-rate
change is
$\Delta C_{\rm NM}(t)
=
100\,\left(C(t)-C_{\rm ref}\right)/C_{\rm ref}$.
The notation $C_{\rm ref}$ is used deliberately: 
this interval provides a common normalization without assuming an undisturbed galactic-cosmic-ray background.

\begin{figure*}[!t]
  \centering
  \includegraphics[width=0.848\textwidth]{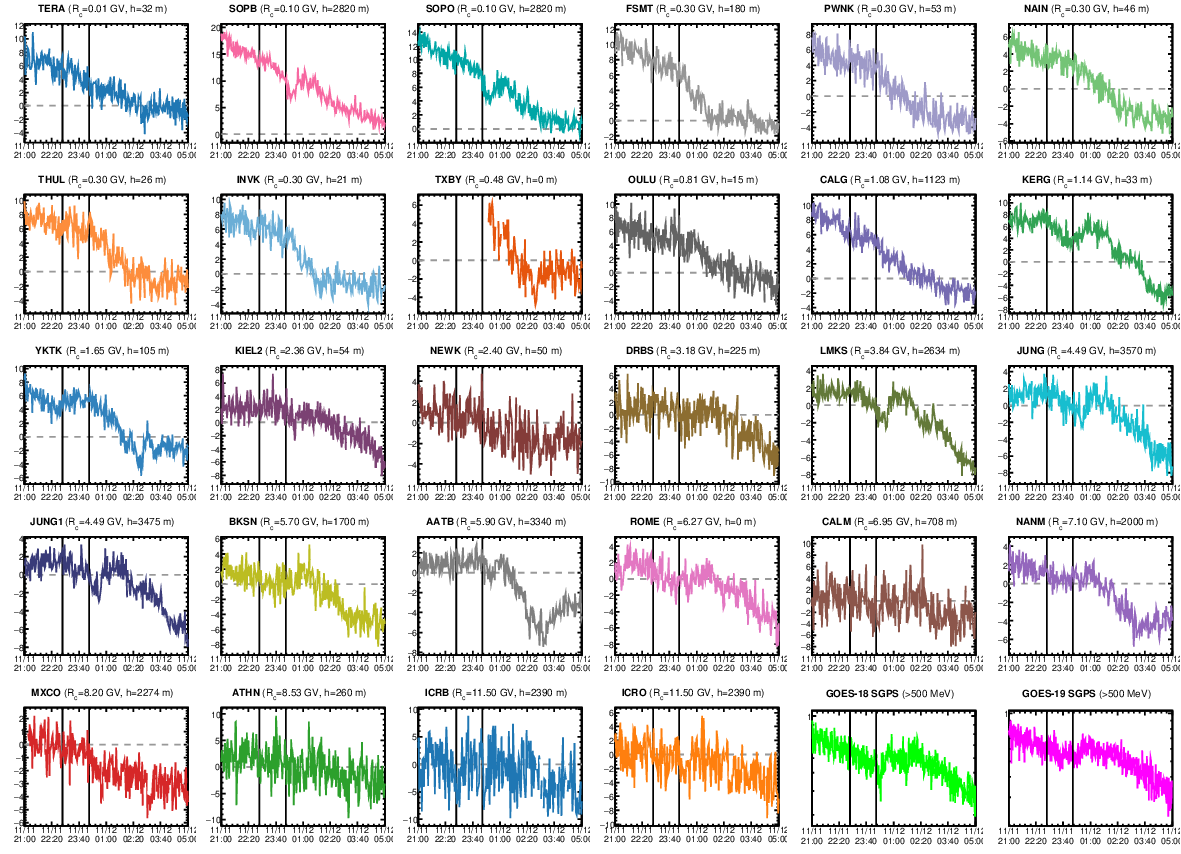}
  \caption{
  High-energy response from 21~UT on 11 November to 05~UT on 12 November. The
  first 28 panels show 2-min NM relative count-rate changes ordered by
  increasing nominal vertical cutoff rigidity $R_c$; for equal $R_c$, the
  higher-altitude station is shown first. Dashed
horizontal lines mark the 0\% reference level for each NM station. The final two panels show the
  1-min GOES-18 and GOES-19 SGPS integral proton intensities above 500~MeV.
  Solid vertical lines mark S1 and S2.}
  \label{fig:nmnetwork}
\end{figure*}

For visual clarity, the fourth panel of Figures~\ref{fig:overview} and \ref{fig:zoom} shows six
stations spanning different cutoff rigidities and contrasting GLE/post-shock
profiles. The full network is shown in Figure~\ref{fig:nmnetwork}. The 28 NM
panels are ordered by increasing nominal vertical cutoff rigidity; for equal
$R_c$, the higher-altitude station is shown first. The final two panels show the
GOES-18 and GOES-19 $>500$~MeV channels over the same interval. This ordering
facilitates comparison but should not be interpreted as a direct mapping
between cutoff rigidity and particle energy.

To characterize the transition from the post-S2 response into the developing
Forbush decrease, we use two fixed NM windows: G (03--06~UT) and H
(06--09~UT) on 12 November. These windows are independent of the low-energy
GOES morphology and are used to test whether the subsequent NM trends develop
a systematic dependence on nominal vertical cutoff rigidity. The G and H
labels are separate from the A--E GOES spectral intervals defined in
Table~\ref{tab:intervals}.
For each station we evaluate the temporal trend in
each window with the Theil--Sen estimator \citep{Theil1950,Sen1968},
$S_{\rm TS}
=
{\rm median}_{j>i}
\left[
\frac{\Delta C_{\rm NM}(t_j)-\Delta C_{\rm NM}(t_i)}{t_j-t_i}
\right]$.

We test monotonic dependence of $S_{\rm TS}$ on nominal vertical cutoff
rigidity $R_c$ using the Spearman rank coefficient $\rho$. Because NM response
also depends on atmospheric depth, station altitude $h$ is treated as a
potential confounding variable and we also calculate the corresponding partial
rank association $\rho(R_c,S_{\rm TS}\,|\,h)$. Statistical significance is
estimated from 5000 two-sided permutation realizations, and the tests are
adjusted using the \citet{BenjaminiHochberg1995} false-discovery-rate procedure; 
adjusted values are denoted $q_{\rm BH}$.
All 28 stations have sufficient 2-min coverage for the G/H slope analysis.
Figure~\ref{fig:nmslopes} shows the resulting trends versus cutoff rigidity and
altitude.

\section{Results}

\subsection{Energy-dependent SEP-event evolution}
\label{sec:protonresults}
Figures~\ref{fig:overview} and \ref{fig:zoom} show the time-dependent proton
response through and after the S1--S2 interval. As described in
Section~\ref{sec:nearearth}, the strongest structured response occurs at
few-to-tens of MeV, with the detailed timing and morphology depending on
energy and spacecraft. Figure~\ref{fig:energyspectra} quantifies this energy
dependence using the common shock-relative intervals A--E.

\begin{figure}[!tbp]
  \centering
  \includegraphics[width=0.85\linewidth]{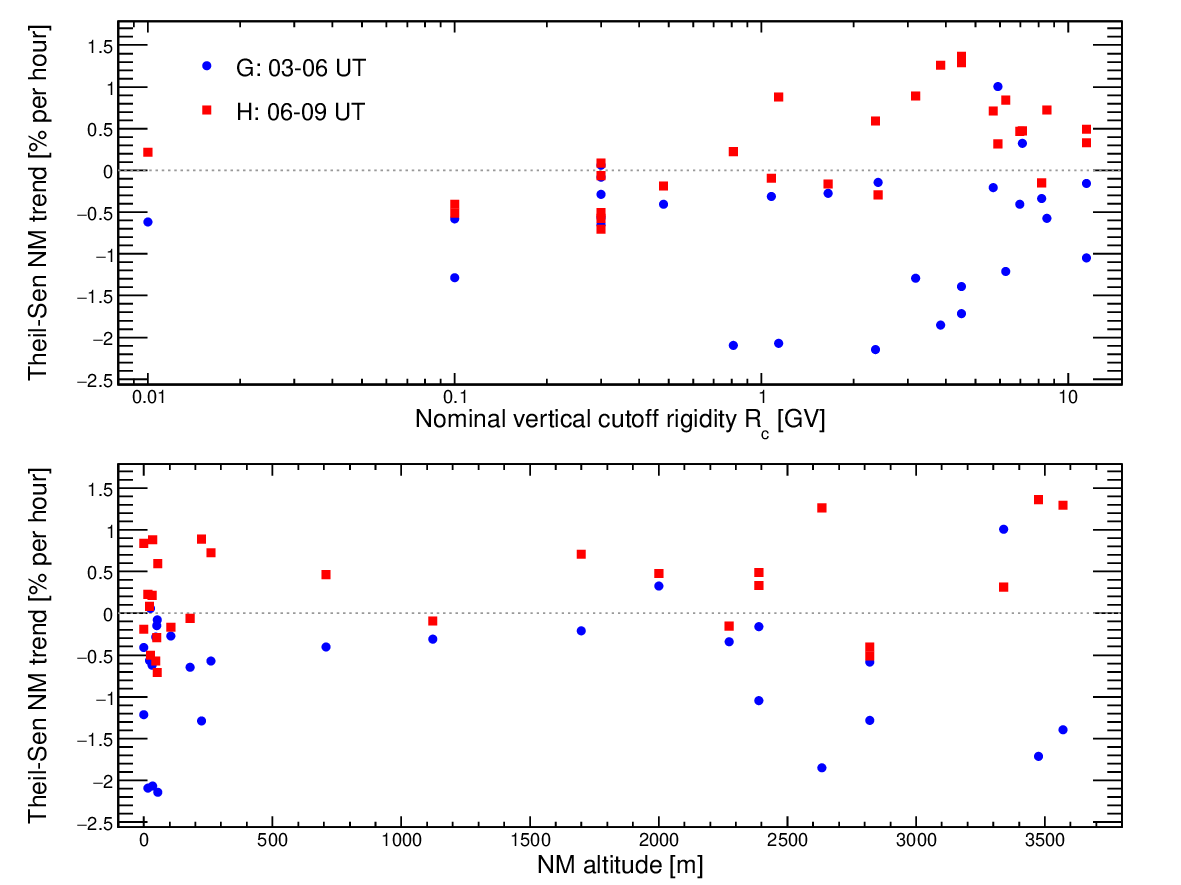}
  \caption{
  NM Theil--Sen slopes during the fixed late-time windows G (03--06~UT) and
  H (06--09~UT) versus nominal vertical cutoff rigidity (top) and station
  altitude (bottom). 
  }
  \label{fig:nmslopes}
\end{figure}



During the interval between S1 and S2 (B), the enhancement is concentrated
mainly below $\sim10$~MeV and becomes weak at higher energies. In each of the
successive post-S2 intervals C--E, both GOES-18 and GOES-19 exhibit a
pronounced relative maximum at a few MeV:
the enhancement rises from the $\sim$1--3~MeV channels toward the
3.40--6.48~MeV region and then decreases rapidly with energy, while the highest
differential channel (267--390~MeV) remains only weakly modified relative to
the pre-S1 state. Thus the observed maximum is a feature of the
\emph{relative} modification; the absolute differential intensity continues to
decrease with energy.

The A-referenced low-energy enhancement is stronger in GOES-18 than in
GOES-19 during the most pronounced post-S2 intervals. Nevertheless, the
location of the relative maximum at several MeV and the rapid weakening
toward hundreds of MeV are common to both measurements. The energy-dependent
response is therefore not an artifact of selecting one GOES spacecraft or of
defining the intervals from a particular low-energy peak, whereas the exact
enhancement factors should not be regarded as spacecraft-independent
quantities.

As shown in Figures~\ref{fig:overview} and \ref{fig:zoom}, the response at
$>500$~MeV is much weaker and more extended in time.
Both GOES follow the overall decay of GLE~77 but show a modest perturbation around and
after S2. The two high-energy profiles are similar in their large-scale
evolution, although their absolute levels and short-timescale fluctuations are
not identical. Neither profile reproduces the pronounced low-energy
double-peaked morphology. The integral nature of this channel also means that
it cannot be interpreted as an additional differential spectral point or
compared directly in amplitude with the 267--390~MeV channel.

The combination of a large modification at few-to-tens of MeV energies, a weak 267--390~MeV differential response, and only a modest broad perturbation above 500~MeV shows that the low- and high-energy populations are not necessarily governed by the same detailed physical processes. They also do not originate from identical pre-existing components. At energies $\lesssim40$~MeV, the population present before S1 includes a residual contribution from the 10 November SEP event in addition to the 11 November event, whereas the relativistic component is dominated by the decaying GLE~77 contribution. The high-energy feature is therefore treated separately from the strongly structured lower-energy enhancement.


\subsection{NM evolution and rigidity-dependent recovery}
\label{sec:nmresults}
Figure~\ref{fig:nmnetwork} shows that the ground-level response to the passage of the S1-S2 complex
is not uniform
across the network. Early in the interval, many low-cutoff stations remain
above their reference levels because the relativistic GLE population has not
yet fully decayed. Around and after S2, some stations show a local enhancement
or shoulder, while others continue to decline or remain comparatively flat.
The NM network therefore does not reproduce a universal counterpart of the
structured several-MeV response seen by GOES.

The contrasting behavior among stations with similar nominal cutoff rigidities
shows that the short-timescale structure cannot be interpreted as a simple
rigidity ordering. Atmospheric response, asymptotic viewing direction,
storm-time geomagnetic transmission, and changes in the pitch-angle
distribution can all contribute. The network subsequently turns downward and
evolves toward the negative count-rate changes of the developing Forbush
decrease.

Figure~\ref{fig:nmslopes} summarizes the fixed late-time Theil--Sen
results.
During G (03--06~UT) there is no
significant rigidity dependence,
$\rho\left(R_c,S_{{\rm TS},G}\right)$=0.10 and $q_{\rm BH}$=0.93.
During H (06--09~UT), by contrast,
$\rho\left(R_c,S_{{\rm TS},H}\right)$=0.60 and $q_{\rm BH}$=0.011,
and the association remains significant after controlling for altitude,
$\rho\left(R_c,S_{{\rm TS},H}\,|\,h\right)$=0.55 and $q_{\rm BH}$=0.018.
Thus higher-cutoff NMs tend to enter recovery earlier or more rapidly during H,
whereas many lower-cutoff stations remain in the declining phase. Because the
geomagnetic field remains strongly disturbed, the nominal vertical cutoff
rigidity does not fully describe the time-dependent particle transmission to
each station. We therefore regard the observed trend as a network-level
association with nominal $R_c$, rather than as a direct measurement of the
rigidity dependence of the heliospheric Forbush decrease.

\section{Discussion}
\label{Discussion}


The near-1-AU interaction established in Section~\ref{sec:preconditioned}
provides the large-scale context for the enhancement at few-to-tens of MeV
energies observed during and following the passage of the S1--S2 complex.
Rather than encountering an isolated shock in nominal solar wind, the particle
population was sampled while a compressed multi-shock environment was passing
near Earth. 

The response at few-to-tens of MeV energies is not readily explained by a simple energy-independent rescaling of the pre-existing spectrum. Moreover, the upstream particles at these energies were not supplied by GLE~77 alone: the 10 November SEP event was still decaying when the 11 November event began and remained part of the population subsequently sampled by the S1--S2 complex. The pronounced response below $\sim40$~MeV can therefore involve processing of a mixed pre-existing SEP population rather than modification of a single-event spectrum. Compression, temporary confinement, diffusive reacceleration of particles already present upstream, changes in pitch-angle scattering, and evolving magnetic connectivity may all contribute, and the present observations do not uniquely separate these processes. Moreover, an ESP intensity maximum need not occur exactly at the local shock: changing magnetic connection to different portions of an extended shock can displace the observed intensity maximum from the shock passage. The energy- and spacecraft-dependent post-S2 maxima are therefore not interpreted as direct signatures of particle acceleration at the locally sampled portion of the shock front.

The GOES-18/GOES-19 comparison adds an important constraint. The shared broad
several-MeV enhancement argues for a common heliospheric driver, but the
detailed morphology differs between the two spacecraft. Figure~\ref{fig:energyspectra}
shows that the same statement applies to the interval-averaged spectral
evolution: both spacecraft independently exhibit a relative maximum at several
MeV followed by a strong decrease toward hundreds of MeV, but the amplitude of
the several-MeV modification is larger in GOES-18 than in GOES-19. 
The cross-spacecraft agreement establishes the robustness of the observed energy dependence, while the disagreement in its magnitude cautions against interpreting a single enhancement factor as purely heliospheric.

Comparable spacecraft-dependent differences are already present during the
strongly anisotropic GLE onset, so anisotropy and viewing geometry are clearly
capable of producing substantial differences in the SGPS profiles. During the severe geomagnetic storm, changes in the magnetospheric configuration can modify the access of interplanetary protons to geostationary orbit in an energy-, direction-, and local-time-dependent manner. In particular, reduced geomagnetic shielding may produce apparent intensity enhancements without a corresponding increase in the upstream interplanetary population. 
Such effects are particularly relevant at lower rigidities, where changes in geomagnetic transmission between the pre-S1 reference interval and the post-shock intervals may contribute to the magnitude and energy dependence of the measured enhancement factors.
Separate flight-unit response and calibration differences may also
contribute to absolute flux offsets. Because the adopted FWHM channel bounds
are the same for the two flight units in this analysis, the different
A-referenced amplitudes in Figure~\ref{fig:energyspectra} cannot be attributed
simply to different nominal energy intervals. The spacecraft dependence of the
low-energy maxima is also why the quantitative spectral comparison uses common
shock-relative windows rather than peak-defined boundaries. The resulting
agreement in the energy dependence is therefore more robust than the detailed
timing or amplitude of any individual low-energy maximum. The comparison with particle measurements outside the magnetosphere is thus essential for assessing the heliospheric contribution to the observed response.

To further assess the relative importance of heliospheric and magnetospheric effects, we examined the Wind/3DP proton measurements near L1. The highest-energy 3DP channel, centered at 4.44~MeV, exhibits a pronounced double-peaked post-shock enhancement similar to that observed by GOES at comparable energies. Accounting for the approximate L1-to-Earth propagation delay, the principal features show a similar temporal evolution. The occurrence of this structured enhancement upstream of the terrestrial magnetosphere demonstrates that substantial restructuring of the several-MeV proton population takes place in the interplanetary medium, independently of storm-time geomagnetic transmission effects. Together with the broad enhancement observed by both GOES spacecraft,
this temporal correspondence supports an important heliospheric
contribution to the observed post-shock morphology. However, storm-time
changes in geomagnetic transmission may significantly affect the magnitude
and energy dependence of the GOES enhancement factors. Differences in
instrumental energy response, particle anisotropy, viewing geometry,
and spatial sampling prevent a reliable quantitative separation of
the heliospheric and magnetospheric contributions.


Solar Orbiter/EPD provides an additional heliospheric comparison that is
independent of terrestrial magnetospheric effects. As shown in
Figure~\ref{fig:context}, Solar Orbiter was located at approximately
0.82~AU and about $18^\circ$ west of Earth in heliolongitude. Nominal
Parker-spiral mapping placed its magnetic footpoint in a similar
longitudinal sector to that of Earth, indicating broadly similar
large-scale magnetic connectivity to the Sun despite the different
heliocentric distances of the two observers. Solar Orbiter nevertheless
sampled a different local interplanetary structure: it encountered the
shock associated with the 11 November parent ICME well before the
corresponding near-Earth arrival, rather than the S1--S2 complex observed
at Earth.

Following that shock, the Solar Orbiter proton measurements show a clear
energy-dependent restructuring of the already elevated SEP population.
The post-shock modification is pronounced from several MeV to tens of MeV
and becomes progressively weaker toward $\sim100$~MeV. Thus, although the
timing and detailed profile cannot be compared directly with the GOES
response, Solar Orbiter shows the same broad tendency for the strongest
post-shock modification to occur at lower energies and to weaken toward
higher energies. Because Solar Orbiter is well outside the terrestrial
magnetosphere, this behavior cannot be produced by geomagnetic cutoff or
transmission effects. The comparison therefore provides independent
evidence that the broad energy-selective response observed near Earth has
a heliospheric component, while the differences in detailed morphology are
consistent with the two observers sampling different portions of a
disturbed and evolving interplanetary environment.

This is also why we do not apply the shock-relative intervals in Table~\ref{tab:intervals} to an interval-normalized OMNI plasma comparison. Although the several-minute timing uncertainty and possible ringing introduced by OMNI propagation are small compared with the multi-hour event evolution, they are sufficient to compromise a one-to-one association between individual proton features and specific IMF or plasma extrema. Applying the same interval boundaries to the OMNI data could therefore imply a temporal correspondence that is not warranted. The OMNI measurements nevertheless robustly establish that the particle evolution occurred within a strongly compressed and structured interplanetary environment, but they do not support a unique association of individual low-energy maxima with particular variations in $B$, $B_z$, density, or solar-wind speed.

\subsection{Relativistic response and transition to Forbush decrease}

The high-energy response to the S1--S2 complex should be interpreted separately from the low-energy double-peaked morphology. Both GOES $>500$~MeV channels show a weak broad perturbation of the decaying GLE population, and multiple NMs show contemporaneous changes, although their morphology varies across the network. The common high-energy behavior is consistent with a heliospheric contribution but does not exclude geomagnetic effects, since the GOES spacecraft operate within the magnetosphere and NM transmission and asymptotic directions change during major storms.

An independent constraint is provided by the SOHO/EPHIN proton measurements
near L1 presented by \citet{Mishev2026}. Their Figure~8 shows proton intensities
from approximately 77 to 450~MeV during the same interval, together with the
two closely spaced forward shocks observed at L1. The EPHIN profiles exhibit
modest structure superposed on the decaying high-energy SEP population across
the shock/sheath interval, with the response most evident toward the lower end
of the EPHIN energy range and progressively less pronounced toward several
hundred MeV. Because SOHO is outside the terrestrial magnetosphere, this
provides independent evidence that at least part of the contemporaneous
high-energy modulation is heliospheric rather than a consequence of
storm-time geomagnetic transmission at geostationary orbit. 
The EPHIN profiles
in the published figure have an apparent time resolution of order 10--15~min
and therefore do not provide a suitable test of finer temporal structure.
Publicly available Level-3 EPHIN proton data are also available, but the
available series appears to contain a data gap extending from the GLE interval
until 13 November, preventing a higher-time-resolution comparison over the
S1--S2 interval.

The weak differential enhancement at 267--390~MeV after the S2 shock is important in this
context. A new locally accelerated component extending efficiently from several
MeV to relativistic energies would be expected to produce a much more coherent
high-energy spectral enhancement than observed. Instead, the data favor
modification of particles already present in the GLE population through some
combination of compression, reduced escape, temporary confinement,
pitch-angle redistribution, and changing connectivity. Local reacceleration
may still contribute at energies below a few tens of MeV, where the modification is
much larger, but it is not required to explain the $>500$~MeV feature.

Magnetic reflection by large-scale structures beyond the observer provides another possible mechanism for redistributing the pre-existing relativistic population. \citet{Bieber2002}, for example, modeled the 14 July 2000 GLE using a magnetic bottleneck associated with an earlier CME beyond 1~AU, which reflected a substantial fraction of the outward-propagating relativistic protons back toward Earth. A qualitatively similar process may have operated here if the compressed S1--S2 structures, after propagating beyond Earth, acted as an outer reflecting boundary for the decaying GLE~77 population. Such magnetic mirroring could produce a sunward-returning component and enhance or prolong the locally observed relativistic intensity without requiring fresh local acceleration. The present measurements, however, do not allow this contribution to be isolated from other forms of confinement and pitch-angle redistribution.

The 20 October 1989 event provides a useful, though temporally different,
precedent. It extended beyond 685~MeV, yet \citet{LarioDecker2002} found that
the high-energy ($\gtrsim39$~MeV) intensities peaked about 1.5~hr before the
local shock and were already decreasing at shock passage, whereas the
$\lesssim8$~MeV intensities peaked at the shock. They attributed the
high-energy population to confinement within a complex plasma structure 
ahead of the shock
rather
than to local shock acceleration. The present event differs in timing, but both
cases illustrate that high-energy SEP evolution in complex interplanetary
structures need not track the local shock profile in a simple way.

At still later times, the NM signal becomes increasingly dominated by the
Forbush response. The residual solar-particle contribution from GLE~77
continues to decay while the same large-scale disturbances begin to suppress
the galactic-cosmic-ray background. The emergence of a network-level cutoff
ordering during H, after the earlier station-dependent short-timescale
behavior, is consistent with this transition. Because atmospheric yield,
asymptotic viewing direction, storm-time transmission, and possible angular
structure in the cosmic-ray distribution can all affect individual stations,
the late correlation is interpreted at the network level rather than as a
direct rigidity spectrum of the Forbush decrease.

\subsection{Role of heliospheric preconditioning}

The near-1-AU interaction in this event illustrates how heliospheric
preconditioning can evolve from a background condition into direct dynamical
interaction. The 10 November 09:36~UT disturbance caught up with the downstream
environment of the slower 9 November CME, producing the compressed multi-shock
region through which an already-elevated energetic-particle population was
subsequently sampled. The preconditioned medium was therefore not merely a
passive background but an evolving component of both the particle-transport
environment and, through the preceding SEP activity, the population available
for subsequent processing.

This geometry extends the relative-position picture discussed by
\citet{LarioEtAl2008} and \citet{LarioKarelitz2014}. The earlier transient had
neither propagated cleanly beyond Earth nor remained as a simple isolated
structure between the Sun and observer. Instead, the faster trailing
disturbance caught up with it in the near-Earth region, so the preconditioned
medium itself became an interacting system.

Preconditioning can also alter the energetic seed population encountered by
subsequent shocks \citep{Gopalswamy2004,Li2012,Wijsen2023}. In the present event,
this effect is directly relevant because the SEP event associated with the
10 November eruption was still ongoing when GLE~77 began. By the time the
S1--S2 complex arrived, the near-Earth energetic-particle population was
therefore a superposition whose composition varied with energy: at lower
energies, particles from the 10 November event remained appreciable together
with the 11 November SEP population, whereas at relativistic energies the
residual population was dominated by GLE~77. The near-1-AU interaction should
therefore be interpreted as modification of an already-established,
energy-dependent mixture of SEP populations, not as the primary acceleration
that produced GLE~77.

Likewise, the observations do not require a scenario in which preconditioning
produced the exceptional speed of the 11 November parent CME. That CME was
already extremely fast when first observed by LASCO. The role demonstrated
most directly here is the creation of a structured heliospheric environment
through which the later particle population evolved. The same interacting
complex was strongly geoeffective, reaching G4 (Severe) storm levels, while the
11 November parent-CME shock arrived only later on 12 November and produced a
second major geomagnetic disturbance.

More generally, associating an SEP time profile with a single parent eruption
can be incomplete during periods of closely spaced CME activity. The population
encountered by a later shock or sheath can retain contributions from multiple
SEP episodes, with their relative importance varying with energy. In the
present event this distinction helps separate the large several-MeV response,
which acted on a mixed pre-existing SEP population, from the much weaker
relativistic perturbation, which primarily reflects modification of the
residual GLE~77 population rather than fresh acceleration of a new component
extending continuously from MeV to GeV energies.

\section{Limitations}
\label{sec:limitations}

The GOES spectral ratios shown in Figure~\ref{fig:energyspectra} use interval
A as a local pre-S1 reference state. This reference is neither quiet nor
attributable to a single SEP event: the 11 November population is already
decaying, while at lower energies a residual contribution from the 10 November
SEP event remains present. The ratios therefore quantify variations relative to
the observed mixed pre-S1 population rather than enhancements above an
extrapolated undisturbed decay. 
The post-S2 intervals are fixed one-hour windows independent of the energy- and spacecraft-dependent proton maxima.
The 16th--84th percentile ranges characterize
temporal variability rather than formal uncertainties, and the effective-energy
treatment approximates the broad, overlapping flight-model responses using
FWHM bounds.

GOES-18 and GOES-19 are both at geostationary orbit. Their agreement in broad
event morphology and in the energy-selective pattern of
Figure~\ref{fig:energyspectra} is useful, but neither provides a measurement
outside the magnetosphere. Differences between their time profiles and
A-referenced spectral ratios may reflect anisotropy and viewing geometry,
storm-time geomagnetic transmission, and flight-unit response or calibration.
The Wind/3DP, SOHO/EPHIN, and Solar Orbiter comparisons show
that related post-shock particle restructuring occurs outside the
terrestrial magnetosphere, but they do not provide a unique
one-to-one reconstruction of the Earth response. In particular,
when accounting for the expected L1-to-Earth propagation delay,
the principal several-MeV Wind and GOES features show close temporal
correspondence, although their detailed amplitudes and morphology
need not be identical.
The EPHIN
profiles shown by \citet{Mishev2026} have an apparent time resolution of order
10--15~min, while Solar Orbiter encountered the disturbance at 0.82~AU before
its arrival at Earth. We therefore treat the common enhancement at
few-to-tens-of-MeV energies and its weakening toward hundreds of MeV as more
robust than the exact timing, amplitude, or numerical enhancement factor
measured by either GOES spacecraft.

Although the 1-min OMNI data resolve finer temporal structure than the 5-min product, uncertainties associated with propagation from the upstream observing spacecraft to the modeled bow-shock nose remain.
Departures from planar phase fronts, uncertain phase-front
orientation, changing solar-wind speed, and spacecraft/source switching can
introduce timing offsets and smearing. S1 and S2 are therefore anchored to the
independent ground-based SC determinations, while the mapping of individual
OMNI discontinuities onto those times remains uncertain. The several-minute
mismatch around the shocks is therefore not interpreted as a physical lag, and
we do not perform an interval-by-interval or point-by-point quantitative
correlation between the proton and OMNI variables.


NM interpretation is limited by the use of nominal vertical cutoff rigidity as
a proxy for detector response. Atmospheric yield functions, asymptotic viewing
directions, storm-time transmission, and evolving particle anisotropy can
produce station-to-station differences. The late H-phase result is therefore a
network-level association with nominal cutoff rigidity rather than a direct
measurement of the intrinsic rigidity dependence of heliospheric Forbush
modulation.

The ADAPT-driven WSA--ENLIL+Cone simulation is used qualitatively to
illustrate the large-scale propagation and interaction of the successive
disturbances rather than to reconstruct the local near-Earth structure.
The cone CMEs do not include internal magnetic fields, and the modeled
magnetic configuration depends on the background ADAPT/WSA solution.
The modeled pile-up therefore provides context for the observed event
sequence but is not used to identify individual ICME boundaries or
detailed magnetic configurations.
\section{Conclusions}

We have analyzed the evolution of the 11 November 2025 SEP event from 
the onset of GLE~77 
into the interacting
near-Earth environment encountered late on 11 November and early on
12 November, while accounting for the residual lower-energy population from the
preceding 10 November SEP event. The principal conclusions are:
\begin{enumerate}
\item The 10 November 09:36~UT disturbance caught up with the downstream
environment of the slower 9 November CME near 1~AU. The near-Earth sequence
contains two shock-associated sudden commencements at 22:52~UT
on 11 November and 00:09~UT on 12 November. The ADAPT-driven
WSA--ENLIL+Cone simulation is consistent with the trailing disturbance entering
a strongly compressed, already disturbed environment, while the 11 November
parent-CME shock reaches Earth 
near 19:30~UT on 12 November.

\item The strongest particle modification occurs at several MeV. GOES-18 shows a pronounced double-peaked post-S2 response, while GOES-19 exhibits the same broad enhancement with different detailed timing and amplitude. The similar structure observed by Wind/3DP near L1 supports a heliospheric origin of the broad enhancement. The differences between the GOES measurements---also evident during the highly anisotropic GLE onset---highlight the role of particle anisotropy and viewing geometry, with possible additional contributions from storm-time geomagnetic transmission and flight-unit response. The quantitative spectral analysis therefore uses common shock-relative windows rather than boundaries defined by individual proton maxima.

\item Independent GOES-18 and GOES-19 differential measurements show the same
strongly energy-dependent response. Relative to the immediate pre-S1 state,
both spacecraft exhibit a maximum modification at several MeV followed by a
rapid decrease toward higher energies, while the 267--390~MeV differential
response is weak. The exact enhancement factors differ between the two
spacecraft, with a more pronounced several-MeV ratio in GOES-18, but the common
energy dependence demonstrates that the spectral selectivity is robust to the
choice of GOES spacecraft. The pre-S1 population is itself energy dependent:
at lower energies it contains a residual contribution from the 10 November SEP
event in addition to the 11 November population. The strong several-MeV
response is therefore compatible with compression, temporary confinement,
reacceleration, and altered transport acting on this mixed pre-existing
population, but the data do not uniquely separate these processes.

\item The relativistic response is qualitatively different from the low-energy
double peak. Both GOES-18 and GOES-19 $>500$~MeV channels and multiple NMs show
a weaker, broader perturbation of the decaying GLE population, while published
SOHO/EPHIN measurements at L1 show modest contemporaneous structure from
approximately 77 to 450~MeV. The NM profiles do not uniformly reproduce the
structured several-MeV morphology, even among stations with similar nominal
cutoff rigidity. Together with the weak differential modification at hundreds
of MeV, 
the independent L1 response supports a heliospheric perturbation of the pre-existing high-energy population and favors modification and redistribution of relativistic particles, with magnetic mirroring by structures beyond Earth representing one possible contribution, rather than a new locally accelerated population extending continuously from MeV to GeV energies.

\item The NM network subsequently evolves into the developing Forbush phase.
With the 2-min data, the 06--09~UT Theil--Sen slopes show a significant
network-level association with nominal cutoff rigidity
($\rho=0.60$, $q_{\rm BH}=0.011$), which remains significant after controlling
for station altitude ($\rho=0.55$, $q_{\rm BH}=0.018$); no corresponding
association is found during 03--06~UT. Because the geomagnetic field is strongly
disturbed, this is interpreted as a network-level cutoff association rather
than a direct measurement of the intrinsic rigidity dependence of heliospheric
Forbush modulation.

\end{enumerate}

The OMNI measurements establish that these changes occurred in a strongly
structured plasma environment, but their propagated timing is not sufficiently
robust to assign individual proton maxima to specific minute-scale IMF or
solar-wind features. Taken together, the observations show that heliospheric
preconditioning can become an active component of SEP evolution: preceding
eruptions can modify both the heliospheric environment and the energetic
particle population subsequently processed within it. In this event, the
shock--sheath complex acted on a multi-event population whose composition
varied with energy, producing a large several-MeV response from a mixed
pre-existing SEP population and a much weaker relativistic perturbation of the
residual GLE~77 population. The qualitatively similar post-shock,
energy-dependent restructuring seen independently by Solar Orbiter further
shows that this type of behavior can arise at other locations in the disturbed
heliosphere, even though the detailed profiles need not be identical from one
observer or structure to another.

\section*{Acknowledgments}

Figure~\ref{fig:context} is based on preliminary analysis by the Moon to Mars Space Weather Analysis Office (M2M SWAO) at NASA/GSFC and on the ADAPT-driven WSA--ENLIL+Cone heliospheric simulation (run 42645) carried out at the NASA/GSFC CCMC. We acknowledge the developers of the ADAPT, WSA, and ENLIL modeling components,
and
the M2M SWAO and CCMC teams supporting their real-time execution and distribution.
We thank B.~T.~Kress for helpful discussions regarding the
GOES SGPS measurements.
We acknowledge support from NASA Heliophysics Space Weather
Research Program's CLEAR SWx Center of Excellence award 80NSSC23M0191. A.~B.
also acknowledges support from NASA program 80GSFC24M0006.

\section*{Data Availability}

GOES-18 and GOES-19 SGPS Level-2 1-min proton measurements are available from
the NOAA NCEI archives at
\href{https://data.ngdc.noaa.gov/platforms/solar-space-observing-satellites/goes/goes18/l2/data/sgps-l2-avg1m/}{GOES-18}
and
\href{https://data.ngdc.noaa.gov/platforms/solar-space-observing-satellites/goes/goes19/l2/data/sgps-l2-avg1m/}{GOES-19}.
Near-Earth IMF, solar-wind, and SYM-H data were obtained from
\href{https://omniweb.gsfc.nasa.gov/}{NASA OMNIWeb}. The Richardson--Cane ICME catalog is available through
\href{https://dataverse.harvard.edu/dataset.xhtml?persistentId=doi:10.7910/DVN/C2MHTH}{Harvard Dataverse}. The ground-based sudden-
commencement times are from the preliminary 2025 SC list of the
\href{https://www.obsebre.es/en/variations/rapid}{International Service on Rapid
Magnetic Variations at Ebre Observatory}, part of the IAGA/ISGI geomagnetic
services. NM measurements and station metadata were obtained from
\href{https://www.nmdb.eu/nest/}{NMDB/NEST}.
Solar-flare and CME parameters in Table~\ref{tab:cme_sequence} are from the
\href{https://kauai.ccmc.gsfc.nasa.gov/DONKI/}{NASA CCMC DONKI catalog}.
Figure~\ref{fig:context} is derived from an ADAPT-driven WSA--ENLIL+Cone
simulation carried out at CCMC; real-time model products are distributed
through \href{https://iswa.ccmc.gsfc.nasa.gov/app/}{ISWA}. Independent
SOHO/LASCO CME classifications and halo-CME space speeds are from the
\href{https://cdaw.gsfc.nasa.gov/CME_list/}{CDAW CME catalog} and the \href{https://cdaw.gsfc.nasa.gov/CME_list/halo/}{CDAW Halo CME catalog}.

\bibliographystyle{aa}
\bibliography{bibliography}

\end{document}